\documentclass[sigconf]{acmart}

\copyrightyear{2027}
\acmYear{2027}
\setcopyright{cc}
\setcctype{by}
\acmConference[WSDM '27]{Proceedings of the Twentieth ACM International Conference on Web Search and Data Mining}{February 15--19, 2027}{Hong Kong, China}
\acmBooktitle{Proceedings of the Twentieth ACM International Conference on Web Search and Data Mining (WSDM '27), February 15--19, 2027, Hong Kong, China}
\acmDOI{10.1145/3862322.3863461}
\acmISBN{979-8-4007-3117-4/2027/02}

\usepackage{amsfonts}
\usepackage{pifont}
\usepackage{paralist}
\usepackage{multirow}
\usepackage{tabularx}
\usepackage{xspace}
\usepackage{algorithm}
\usepackage{algpseudocode}
\usepackage{float}
\usepackage{placeins}
\usepackage{caption}
\definecolor{cpPrimary}{HTML}{1F4E9D}
\definecolor{cpAccent}{HTML}{D77B1F}
\definecolor{cpWarn}{HTML}{C0392B}
\definecolor{cpNeutral}{HTML}{566573}

\usepackage{tikz}
\usetikzlibrary{arrows.meta,positioning,calc,fit,shadows,backgrounds,%
  shapes.geometric,shapes.symbols,shapes.misc,decorations.pathreplacing,%
  decorations.pathmorphing,patterns}

\DeclareGraphicsExtensions{.pdf,.png,.jpg,.eps}
\graphicspath{{./}{../figures/}{figures/}}

\makeatletter
\newcommand{\removelatexerror}{\let\@latex@error\@gobble}
\makeatother
\newcommand{\circled}[1]{%
  \raisebox{-0.3em}{%
    \sbox0{\scalebox{1.9}{\ding{108}}}%
    \rlap{\makebox[1.3em][c]{\usebox0}}%
    \makebox[1.3em][c]{\raisebox{\dimexpr.5\ht0-.5\dp0-.62ex\relax}{\fontsize{6.5}{6.5}\selectfont\bfseries\color{white}#1}}%
  }%
}
\newcommand{\sstitle}[1]{\smallskip\noindent\textbf{#1.\/}}

\newcommand{\toolname}{\texttt{MCP-LLM}\xspace}

\newcommand{\req}[1]{\textbf{R#1}}

\newcommand{\cmark}{\ding{51}}
\newcommand{\xmark}{\ding{55}}

\theoremstyle{acmplain}
\newtheorem{proposition}{Proposition}[section]

\newtheorem{corollary}{Corollary}[section]
\theoremstyle{acmdefinition}

\theoremstyle{acmplain}

\newtheorem{myprob}{Problem}[section]

\def\Snospace~{\S{}}

\begin{document}

\setlength{\belowdisplayskip}{2pt}
\setlength{\belowdisplayshortskip}{2pt}
\setlength{\abovedisplayskip}{2pt}
\setlength{\abovedisplayshortskip}{2pt}

\title{Mining Community Profiles in LLM-Contaminated Social Data}

\author{Dong Duc Anh Nguyen}
\email{dongducanh.nguyen@griffithuni.edu.au}
\affiliation{%
  \institution{Griffith University}
  \city{Gold Coast}
  \country{Australia}
}

\author{Trinh Pham}
\email{trinh.pk@vinuni.edu.vn}
\affiliation{%
  \department{VinUni Bigdata Research Institute}
  \institution{VinUniversity}
  \city{Hanoi City}
  \country{Vietnam}
}

\author{Minh Hieu Nguyen}
\email{hieu.nm3@vinuni.edu.vn}
\affiliation{%
  \department{VinUni Bigdata Research Institute}
  \institution{VinUniversity}
  \city{Hanoi City}
  \country{Vietnam}
}

\author{Hongzhi Yin}
\email{h.yin1@uq.edu.au}
\affiliation{%
  \institution{The University of Queensland}
  \city{Brisbane}
  \country{Australia}
}

\author{Thanh Tam Nguyen}
\email{t.nguyen19@griffith.edu.au}
\affiliation{%
  \institution{Griffith University}
  \city{Gold Coast}
  \country{Australia}
}

\author{Quoc Viet Hung Nguyen}
\email{henry.nguyen@griffith.edu.au}
\affiliation{%
  \institution{Griffith University}
  \city{Gold Coast}
  \country{Australia}
}

\author{Jun Jo}
\email{j.jo@griffith.edu.au}
\affiliation{%
  \institution{Griffith University}
  \city{Gold Coast}
  \country{Australia}
}

\renewcommand{\shortauthors}{Dong Duc Anh Nguyen et al.}

\begin{abstract}
Online community profiles summarize what a group's members discuss and support moderation, recommendation, and measurement. When LLM-generated posts are mixed with human content, however, the observed profile no longer represents human members alone. Aggregate topic counts generally cannot determine the generated fraction because different human--LLM mixtures can produce the same observation. We propose \toolname{}, a partial-identification framework for recovering human community profiles from such contaminated aggregates. Topic-wise ratios against an independent generator sample give the exact range of compatible contamination shares, and scalar inversion reconstructs the profile at its upper end. We prove that, under this model, the sample is necessary and the upper end is exact when some topic lacks human posts, otherwise overstating the share. On $70$ communities with synthetically injected LLM posts and supplied model constants, \toolname{} cuts profile error by $16.7\%$--$18.4\%$ over the strongest aggregate alternative, in seconds for thousands of communities.
\end{abstract}



\maketitle

\section{Introduction}\label{sec:intro}

An online community profile condenses a group's posts into an account of what its members discuss and propagate. Classical community profiling estimates this content summary alongside membership and diffusion structure~\cite{cai2017profiling}. The summary is useful only while attributed posts remain evidence about the people in the group. That premise is weakening: machine-generated text occupies a measurable, community-dependent share of activity on a major social platform~\cite{mgtreddit2025, shin2026qastars}, and large language model (LLM) agents can populate social-interaction environments at million-agent scale~\cite{yang2024oasis}. Once generated and human posts are pooled, the profile describes both members and generators but is still interpreted as a profile of the members.

\begin{figure}[!t]
\centering
\includegraphics[width=\columnwidth]{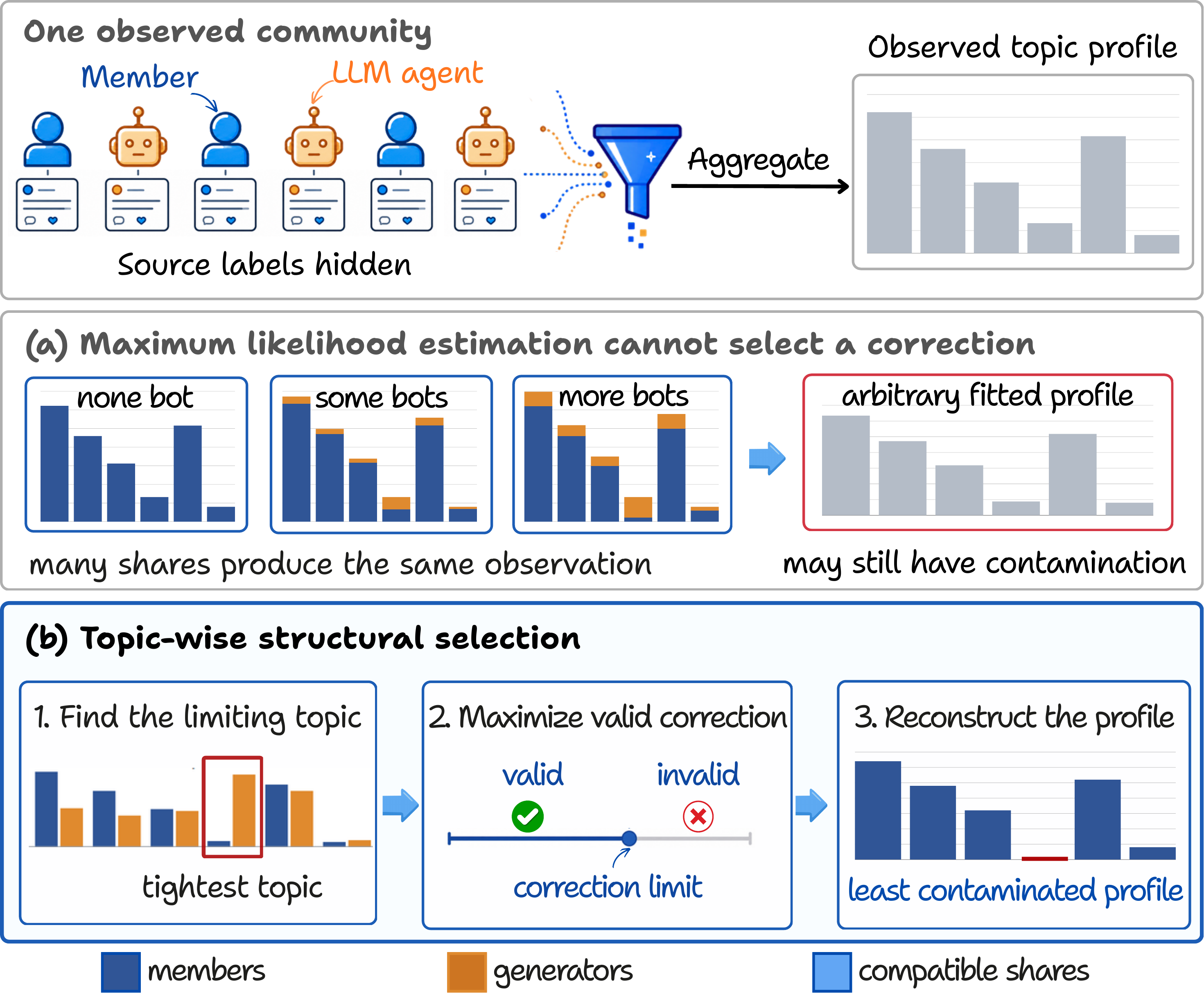}
\vspace{-2.2em}
\caption{Community profiling in LLM era. (a)~Many generator shares can yield the same observation. (b)~Under an exact anchor, maximal valid correction recovers the true profile.}
\Description{The diagram shows one observed community where posts from members and LLM agents are aggregated into an observed profile with hidden source labels. Panel (a) shows that maximum likelihood estimation cannot select a correction because different agent shares produce the same observation, leading to an arbitrary fitted profile. Panel (b) illustrates topic-wise structural selection in three steps: 1. finding the member-silent topic, 2. finding the largest compatible correction, and 3. reconstructing the least contaminated profile.}
\label{fig:teaser}
\vspace{-2.2em}
\end{figure}

Prior work falls short. Community profiling treats every attributed post as member evidence, absorbing LLM posts on topics members avoid (\autoref{fig:teaser})~\cite{cai2017profiling, subsearch2025, zhang2025hacd, gou2025search}. Screening does not help: LLM agents are harder to detect than classical bots, and their errors pass into the profile~\cite{botsim2025, cheng2025finegrained, llmpollution2025}. Corpus-wide machine-text rates~\cite{liang2024monitoring, mgtreddit2025} miss that generated text varies by community and amplifies its traits~\cite{yang2024oasis, chopra2025limits, genexag2025, personacollapse2026}. Mixture-proportion and partial-identification methods bound a component's weight~\cite{blanchard2010ssnd, scott2015rate, manski2003partial, tamer2010partial}, not an imitated profile. What is missing is recovery from aggregate counts when sources are hidden and the contaminant tracks the profile.

Generated text is not pure noise: outputs for different personas converge to shared patterns~\cite{personacollapse2026}, errors correlate across model families~\cite{correrr2025}, and agents exaggerate what they imitate~\cite{genexag2025}. A shared generator distribution could thus replace per-post labels with per-community weights, but three challenges remain. \emph{First}, under this model mixed communities cannot reveal that distribution; it needs independent generator data. \emph{Second}, a whole interval of shares reproduces the same counts, so likelihood cannot pick one. \emph{Third}, imitation makes recovery more than background subtraction: it must undo a profile-dependent mixture and bound the error.

We propose \toolname{}, a partial-identification framework for mining human community profiles from contaminated topic counts.
It estimates the generator distribution from an independent corpus; the smallest topic-wise ratio of each community's observed to generator mass then gives its largest compatible exposure. Scalar bisection reconstructs the profile at the selected share and verifies that it reproduces the counts; a global stability bound limits its error under an approximate anchor. No individual post is scored. The first two steps follow mixture-proportion estimation; the profile-dependent inversion and its stability bound are new.

The contributions of our paper are as follows:
\begin{compactitem}
\item We formulate human-conditional profiling under profile-dependent LLM contamination and introduce \toolname{}, using aggregate topic counts, never individual labels.
\item We estimate the shared component from an independent generator sample, then derive a maximal compatible exposure score, an exact interval, and a two-sample confidence endpoint by coordinate ratios.
\item We reconstruct the selected profile by certified scalar inversion, prove a global selection-to-profile stability bound, and give a cheaper residual profile with its error decomposition.
\item We evaluate on $70$ real communities with injected and prompted LLM posts against eight baselines, including two zero-shot detectors; \toolname{} is more accurate than aggregate baselines and faster than pooled likelihood fitting.
\end{compactitem}

\section{Related Work}\label{sec:related}

\sstitle{Community profiling and generator behaviour} Community detection assigns people to groups; profiling also estimates their content~\cite{cai2017profiling}, and membership methods span robust estimation, mesoscopic structure, entropy objectives, and AI-entity partitioning~\cite{subsearch2025, zhang2025hacd, xian2025entropy, liu2024dag, gou2025search, chen2025qdisco, chiu2025hybrid}; we take it as given. Where that family treats every attributed post as member evidence, \toolname{} models it as a source mixture whose contaminant follows two regularities of persona-conditioned agents, which already stand in for missing users~\cite{yang2024oasis, huang2026policysim, huang2025simulator, chopra2025limits}: agents exaggerate what they imitate~\cite{genexag2025}, and distinct personas collapse towards shared patterns~\cite{personacollapse2026}.

\sstitle{Machine-generated text prevalence and detection} Reference-based methods estimate a corpus's machine-generated fraction without document labels~\cite{liang2024monitoring}; prevalence varies by community~\cite{mgtreddit2025}, consumption is shifting~\cite{shin2026qastars, dai2024retrievers, dai2025alignment, hu2025truthdecay}, and topic models target it~\cite{wang2025chatgpttopics}. At the item level, model-driven accounts resist classical detectors~\cite{botsim2025, yang2024sebot}, detection asks how much of a document a model wrote~\cite{cheng2025finegrained}, and benchmark, evaluation, and adaptation choices limit accuracy transfer~\cite{hays2023benchmark, kim2025temporality, llmpollution2025, pham2026efficient, pham2026learning}. Both need a corpus fraction or an item decision first; \toolname{} needs neither.

\sstitle{Mixture proportions and partial identification} Mixture-proportion estimation identifies a component's maximal weight, which equals the generating weight under an anchor topic~\cite{blanchard2010ssnd, scott2015rate, ramaswamy2016kernel}. Related work decontaminates mutual mixtures~\cite{katzsamuels2019decon, zhang2025contaminated}, uses anchor words~\cite{arora2013practical}, and reports compatible sets~\cite{manski2003partial, tamer2010partial}. \toolname{} inherits the minimum-ratio weight, its feasible interval, anchor exactness, non-identifiability without a reference, and the two-sample upper bound~\cite{scott2015rate, garg2021mpe}. These stop at the shared exposure and residual. \toolname{} adds the step to a nonlinearly imitated profile: uniqueness at each compatible share, sharp inverse stability, and a profile-error radius (\autoref{sec:method}).

\begin{table}[!h]
\centering
\vspace{-1em}
\caption{Functional comparison; ``No item labels'' means no per-item source prediction. For mixture-proportion estimation, ``Exact set'' is on the exposure scale.}
\label{tab:novelty}
\vspace{-1em}
\footnotesize
\setlength{\tabcolsep}{2.5pt}
\resizebox{\columnwidth}{!}{%
\begin{tabular}{lccccc}
\toprule
Approach & \shortstack{Group\\profile} & \shortstack{No item\\labels}
 & \shortstack{Profile-dep.\\mixture} & \shortstack{Exact\\set} & \shortstack{Reference\\uncertainty} \\
\midrule
Community profiling~\cite{cai2017profiling} & \cmark & \cmark & \xmark & \xmark & \xmark \\
Corpus mixture monitoring~\cite{liang2024monitoring} & \xmark & \cmark & \xmark & \xmark & \xmark \\
Mixture-proportion estimation~\cite{blanchard2010ssnd, scott2015rate, garg2021mpe} & \xmark & \cmark & \xmark & \cmark & \cmark \\
LLM-agent detection~\cite{botsim2025} & \xmark & \xmark & \xmark & \xmark & \xmark \\
Contaminated peer prediction~\cite{zhang2025contaminated} & \xmark & \cmark & \cmark & \xmark & \xmark \\
Partial identification~\cite{manski2003partial, tamer2010partial} & \xmark & \cmark & \xmark & \xmark & \xmark \\
\toolname{} & \cmark & \cmark & \cmark & \cmark & \cmark \\
\bottomrule
\end{tabular}}
\vspace{-1em}
\end{table}

\autoref{tab:novelty} contrasts the closest alternatives. Item-level detection is a relevant response to contamination, but returns source scores rather than a profile-level identified set. Given community membership, \toolname{} uses topic counts to report all compatible human profiles and the one selected by its structural rule.
\section{Problem Formulation}\label{sec:formulation}

\sstitle{Preliminaries} Communities are indexed $c=1,\dots,C$ and topics $k=1,\dots,K$. Each document has a community assignment supplied by declared membership---a subreddit, group, or channel---or by an upstream membership method~\cite{subsearch2025, gou2025search}. \toolname{} begins after that assignment and uses only per-community topic counts; it neither infers membership nor uses friendship or diffusion edges. Community $c$ has a \emph{human content profile} $\theta_c\in\Delta^{K-1}$, and classical profiling estimates it as the mixture that best explains the observed content of $c$'s members~\cite{cai2017profiling}. \autoref{tab:notation} collects the notation.

\begin{table}[!h]
\centering
\caption{Summary of important notations.}
\label{tab:notation}
\vspace{-1em}
\footnotesize
\begin{tabularx}{\columnwidth}{@{}lX@{}}
\toprule
Symbol & Description \\
\midrule
$C$, $K$, $n_c$ & communities, topics, posts in community $c$ \\
$\theta_c$, $p_c$ & human content profile of community $c$; its observed topic distribution \\
$\phi$, $n_\phi$ & shared generator distribution; generator-reference sample size \\
$\gamma$, $\lambda$, $\mathcal{S}_\gamma$ & exaggeration exponent; sharpened-part weight; sharpening operator \\
$\mathcal{T}_s$, $\operatorname{TV}$ & fixed-share observation map \autoref{eq:tmap}; total variation \\
$a_c$, $a^{*}(p\,|\,\phi)$ & shared-component exposure $\varepsilon_c(1-\lambda)$; its maximal functional \autoref{eq:endpoints} \\
$\bar{\varepsilon}(p)$, $\varepsilon_{\max}$ & identified-set upper endpoint; operational share cap, $\varepsilon_{\max}<1$ \\
$s_c$, $\widehat s_c$ & selected share $\min\{\bar\varepsilon(p_c),\varepsilon_{\max}\}$ and its estimate \\
$\theta^{(s)}$, $c_s$ & witness at share $s$; stability constant $(1-s)+s\lambda K^{1-\gamma}$ \\
$L_k$, $\bar{\varepsilon}_\delta(\hat p)$ & reference lower confidence limit; two-sample upper endpoint \\
\bottomrule
\end{tabularx}
\vspace{-1em}
\end{table}

\sstitle{Contamination index} Contamination can be measured over accounts, posts, or diffusion links, and these indices need not agree~\cite{goel2016structural,mgtreddit2025}. This paper studies only the post-level share $\varepsilon_c$, because a content profile is fitted to posts. We neither assume nor evaluate an ordering among the three indices.
\label{eq:indices}

\sstitle{Generative model} Synthetic content in community $c$ is drawn from a two-component contaminant
\begin{equation}
\begin{aligned}
\psi_c &= \lambda\,\underbrace{\mathcal{S}_\gamma(\theta_c)}_{\text{community-shaped}}
        +(1-\lambda)\,\underbrace{\phi}_{\text{shared generator distribution}},\\
p_c &= (1-\varepsilon_c)\theta_c + \varepsilon_c\psi_c ,
\end{aligned}
\label{eq:obs}
\end{equation}
with $\mathcal{S}_\gamma(\theta)_k\propto\theta_k^{\gamma}$, $\gamma>1$ and $\lambda\in[0,1)$. Both components are assumptions. The first is the simplest topic-level analogue of trait exaggeration~\cite{genexag2025}, keeping silent topics silent and over-representing dominant ones; the second models patterns shared across personas and models~\cite{personacollapse2026, correrr2025}. At $\gamma=1$ imitation is linear and the residual of \autoref{eq:repar} already equals the profile, so the inversion below matters only for $\gamma>1$; \autoref{sec:exp:modelfree} fits both forms. Counts do not identify $\lambda$ and $\gamma$; they are supplied, fitted or swept (\autoref{sec:exp:sens}). Write $\psi(\theta)=\lambda\mathcal{S}_\gamma(\theta)+(1-\lambda)\phi$.

\sstitle{Fixed-share observation map} Holding the share at a declared value $s$ turns \autoref{eq:obs} into one map of the profile alone,
\begin{equation}
\mathcal{T}_s(x)=(1-s)\,x+s\,\psi(x),
\qquad
\operatorname{TV}(u,v)=\tfrac12\lVert u-v\rVert_1,
\label{eq:tmap}
\end{equation}
for $x,u,v\in\Delta^{K-1}$, where $\operatorname{TV}$ is the total variation distance, so that $p_c=\mathcal{T}_{\varepsilon_c}(\theta_c)$. Two questions must be kept apart. \emph{Share identification} asks which $\varepsilon_c$ the counts admit; \autoref{sec:method:eps} shows its answer is a set, not a point. \emph{Inversion stability} asks how accurately the profile can be read back from $p_c$ given a share; it concerns map \autoref{eq:tmap} at that share (\autoref{sec:method:theta}). Neither answers the other: a perfectly conditioned inverse at a wrong share still returns the wrong profile, so the two are composed rather than conflated.

\sstitle{Two estimands} The shared generator distribution enters every community through the same product, so it is worth naming that product before asking what the data determine. Collecting the terms of \autoref{eq:obs} that do not involve $\phi$,
\begin{equation}
p_c=(1-a_c)\,g_c+a_c\,\phi,
\qquad
a_c=\varepsilon_c(1-\lambda),
\label{eq:repar}
\end{equation}
where $g_c\propto(1-\varepsilon_c)\theta_c+\varepsilon_c\lambda\mathcal{S}_\gamma(\theta_c)$ is the \emph{shared-component residual}: everything its members and their imitators contribute. We call $a_c$ the \emph{shared-component exposure}: the observed mass from the shared generator. The factors in $a_c=\varepsilon_c(1-\lambda)$ separate only given $\lambda$. Distinguishing $a_c$ from $\varepsilon_c$ matters because different pairs $(\varepsilon_c,\lambda)$ yield the same exposure, so aggregate counts determine the shared component's maximal weight before the total contamination share.

\sstitle{Generator reference data} Counts never pin down $\phi$ (\autoref{prop:regid}), so we assume an \emph{independent generator reference sample}: $n_\phi$ documents of generator output produced without community context and mapped into the same topics. It estimates the shared component rather than the community-conditioned $\psi_c$, provided it matches the operative $\phi$, which the aggregates cannot check (\autoref{sec:further}, \autoref{sec:exp:modelfree}); its size enters every confidence statement.

\begin{myprob}[Human-conditional profiling]\label{def:problem}
Given $\{\hat p_c\}$ from observations and a reference sample, report each community's compatible pairs $(\theta_c,\varepsilon_c)$, its maximal shared exposure, and the profile a selection rule implies. Under anchor conditions, the profile--share pair at the upper endpoint equals the generating pair.
\end{myprob}

\sstitle{Requirements}
We argue that three requirements are necessary to design a solution for \autoref{def:problem}.
\begin{compactitem}
\item[(\req{1})] Avoid item-level labels; use aggregate counts. Detectors degrade under shift, new generators and short texts, and LLM accounts resist bot detection~\cite{dugan2024raid, botsim2025, pham2026efficient}.
\item[(\req{2})] Estimate the shared generator distribution from an independent generator sample, since under this model the contaminated pool cannot identify it.
\item[(\req{3})] Report the identified set with an explicit selection rule and a confidence endpoint covering both samples; a single fitted point would hide that many shares fit equally.
\end{compactitem}

\begin{figure*}[t]
\centering
\includegraphics[width=\textwidth]{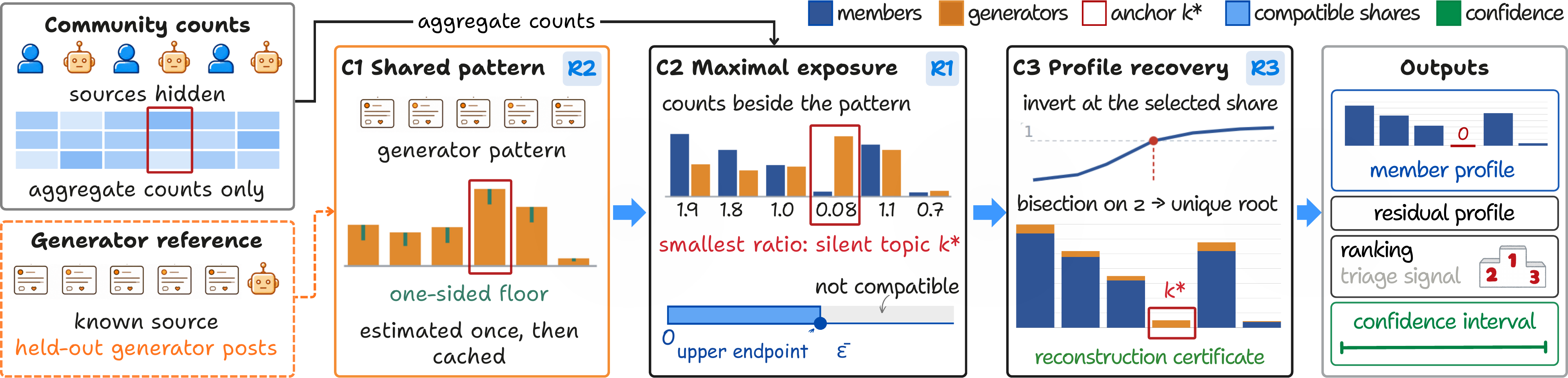}
\vspace{-2em}
\caption{\toolname{} overview. \circled{C1} estimates the shared generator distribution from held-out posts. \circled{C2} uses aggregate counts to select maximal compatible exposure. \circled{C3} reconstructs and certifies the selected profile. Red traces the minimum-ratio topic to its recovered zero; outputs include member and residual profiles, ranking, and a confidence interval.}
\Description{An icon-first dependency diagram has two input cards: aggregate community counts with hidden post sources, and held-out generator documents with known source. The documents feed C1, which produces an orange topic pattern with lower-limit whiskers. Community counts bypass C1 and meet that pattern at C2, where paired bar charts show a numeric ratio per topic and mark the minimum at the silent topic. C3 shows a rising bisection curve, then bars split into blue member and orange generator signal, with no blue member mass at the silent topic. The output card contains a member-profile chart, a residual-profile label, ranking bars, and an interval whisker.}
\label{fig:framework}
\vspace{-1em}
\end{figure*}

\sstitle{Framework overview}
\autoref{fig:framework} maps \req{1}--\req{3} to three components. \circled{C1} estimates $\phi$ with simultaneous lower confidence limits from an independent reference sample (\req{2}). \circled{C2} computes each community's maximal exposure from aggregate counts alone (\req{1}) and selects the identified set's upper endpoint. \circled{C3} reconstructs the unique profile at that share, certifies that it reproduces the counts, bounds its error, and forms the confidence endpoint (\req{3}). Likelihood cannot choose among compatible shares, which all fit equally.

\section{Methodology}\label{sec:method}

We present \autoref{fig:framework}'s three components by data flow: \circled{C1} estimates the shared generator distribution, \circled{C2} computes each community's compatible exposure and selects a share, and \circled{C3} reconstructs the implied profile. Results appear with their components.

\subsection{Estimating the Shared Distribution}\label{sec:method:phi}

\sstitle{Input} \toolname{} takes the given community assignments, a matrix of per-community topic counts $x_{ck}$, and $n_\phi$ reference documents of known generator output, all mapped into the same $K$ topics. It never scores, labels, or ranks an individual account. Every subsequent step operates on these aggregates alone.

\sstitle{Reference estimate} We use Jeffreys smoothing for point selection and retain raw counts for exact confidence limits:
\begin{equation}
\widetilde\phi_k=\frac{r_k+1/2}{n_\phi+K/2},
\qquad
L_k=\mathrm{Beta}^{-1}\!\big(\tfrac{\delta_\phi}{K};\,r_k,\,n_\phi-r_k+1\big),
\label{eq:phihat}
\end{equation}
where $r_k$ counts reference documents on topic $k$ and $L_k$ is the one-sided Clopper--Pearson lower limit at level $1-\delta_\phi/K$~\cite{clopper1934}, with $L_k=0$ when $r_k=0$. The symmetric half-count keeps point ratios finite in sparse cells, while raw counts retain exact confidence limits. We treat the topic map as fixed, so its fitting uncertainty lies outside the guarantees below.

\sstitle{Why reference data are necessary} The following result establishes the operating boundary of \circled{C1}. Aggregate community profiles do not identify $\phi$ over the stated model class.

\begin{proposition}[Shared-component non-identifiability]\label{prop:regid}
Fix any candidate $\phi'$ with positive coordinates. For every finite $\{p_c\}\subset\operatorname{int}\Delta^{K-1}$ there exist shares $e_c>0$ and profiles $\{\theta_c\}$ reproducing every $p_c$ under \autoref{eq:obs} with $\phi'$. Thus the observation map is non-injective in $\phi$: it is not identified from $\{p_c\}$ alone, however many are pooled.
\end{proposition}

\begin{proof}[Proof Sketch]
Apply the existence construction of \autoref{thm:set} with distribution $\phi'$: any $e_c\in(0,\min_k p_{ck}/((1-\lambda)\phi'_k)]$, a positive threshold since $p_c$ is interior, admits a witness. Distinct candidate distributions thus generate identical data, and adding communities adds equally explainable observations rather than constraints.
\end{proof}

\noindent Held-out generator output therefore supplies information the contaminated pool does not. Where a reference corpus is unavailable, a coordinate-quantile floor over the pool remains usable only as a heuristic score, evaluated as a baseline in \autoref{sec:exp:main} and discussed in \autoref{sec:further}.

\subsection{Estimating Exposure and Selecting the Share}\label{sec:method:eps}

Fix a community and drop its subscript. For $p\in\operatorname{int}\Delta^{K-1}$ and a shared generator distribution $\phi$ with positive coordinates, define
\begin{equation}
a^{*}(p\,|\,\phi)=\min_k \frac{p_k}{\phi_k},
\qquad
\bar{\varepsilon}(p)=\frac{a^{*}(p\,|\,\phi)}{1-\lambda}.
\label{eq:endpoints}
\end{equation}
The first is $\phi$'s maximal weight in any $p=(1-a)h+a\phi$, matching finite-alphabet class-prior estimation~\cite{blanchard2010ssnd,scott2015rate,ramaswamy2016kernel}. The second converts this to a contamination share via $\lambda$. Though the non-$\phi$ part depends on the target profile, this yields an exact interval and unique profiles across shares.

\begin{theorem}[Exact identified set and unique witness]\label{thm:set}
Let $\mathcal{E}(p)=\{e\in[0,1):\exists\,\theta\in\Delta^{K-1}$ with $p=(1-e)\theta+e[\lambda\mathcal{S}_\gamma(\theta)+(1-\lambda)\phi]\}$. Then
$\mathcal{E}(p)=[0,\bar\varepsilon(p)]\cap[0,1)$,
and for every $e\in\mathcal{E}(p)$ the witness $\theta^{(e)}$ is unique. Write $A=1-e$, $B=e\lambda$, and $y=p-e(1-\lambda)\phi$. If $B=0$, then $\theta^{(e)}=y/A$ in closed form. If $B>0$, it is the solution of
\begin{equation}
(1-e)\,\theta_k+\frac{e\lambda}{z}\,\theta_k^{\gamma}=y_k,
\qquad
z=\textstyle\sum_j\theta_j^{\gamma},
\label{eq:witness}
\end{equation}
and is computable by bisection on the single scalar $z\in[K^{1-\gamma},1]$.
\end{theorem}

\begin{proof}[Proof Sketch]
Feasibility is $y=p-e(1-\lambda)\phi\ge0$, i.e.\ $e\le\bar\varepsilon(p)$. For $e\lambda>0$, $(1-e)x+(e\lambda/z)x^{\gamma}=y_k$ has a root $x_k(z)$ increasing in $z$; power-mean bounds give one $z^{\star}\in[K^{1-\gamma},1]$ with $\sum_k x_k(z^{\star})=1$, which forces $z^{\star}=\sum_k x_k(z^{\star})^{\gamma}$, so $x(z^{\star})$ is the only witness.
\end{proof}

\noindent Every share in $\mathcal{E}(\hat p_c)$ has a witness that reproduces the counts, so the pooled likelihood $\sum_{c,k}x_{ck}\log m_{ck}$ is flat there and \circled{C2} needs a structural rule. With $\widetilde p_{ck}=(x_{ck}+1/2)/(n_c+K/2)$,
\begin{equation}
\widehat a^{*}_c=\min_k\frac{\widetilde p_{ck}}{\widetilde\phi_k},
\qquad
\widehat\varepsilon^{\mathrm{end}}_c=\frac{\widehat a^{*}_c}{1-\lambda},
\qquad
\widehat s_c=\min\{\widehat\varepsilon^{\mathrm{end}}_c,\varepsilon_{\max}\},
\label{eq:epshat}
\end{equation}
a $K$-fold minimum without search or $\gamma$ and a \emph{maximal compatible exposure score}, not a general point estimate; the endpoint is unique to the set and exact under an anchor. The solver's untuned cap $\varepsilon_{\max}=0.95$ keeps the human coefficient in \autoref{eq:witness} positive; at population quantities $s_c=\min\{\bar\varepsilon(p_c),\varepsilon_{\max}\}$, assuming
\begin{equation}
\varepsilon_c\le\varepsilon_{\max}<1,
\label{eq:oprange}
\end{equation}
so that $0\le s_c-\varepsilon_c\le\bar\varepsilon(p_c)-\varepsilon_c$; above the cap, even an exact anchor gives a capped, inexact reconstruction.

\begin{theorem}[Slack identity and anchor exactness]\label{thm:endpoint}
For the generating pair $(\varepsilon_c,\theta_c)$,
\begin{equation}
\bar\varepsilon(p_c)-\varepsilon_c
=\min_k\frac{(1-\varepsilon_c)\theta_{ck}+\varepsilon_c\lambda\mathcal{S}_\gamma(\theta_c)_k}{(1-\lambda)\phi_k},
\label{eq:slack}
\end{equation}
with equality, not merely an upper bound. Hence $\bar\varepsilon(p_c)=\varepsilon_c$ exactly iff some topic $k^\star$ has $\theta_{ck^\star}=0$ and $\phi_{k^\star}>0$; and if instead $\theta_{ck}\le\tau$ for some $k$, then
$0\le\bar\varepsilon(p_c)-\varepsilon_c\le\big[(1-\varepsilon_c)\tau+\varepsilon_c\lambda K^{\gamma-1}\tau^{\gamma}\big]/\big((1-\lambda)\phi_k\big)$.
\end{theorem}

\begin{proof}[Proof Sketch]
Dividing \autoref{eq:obs} by $(1-\lambda)\phi_k$ makes each ratio $\varepsilon_c$ plus a non-negative term, and the minimum over $k$ preserves the identity. The anchor case sets the numerator to zero; the approximate case bounds $\mathcal{S}_\gamma(\theta)_k\le K^{\gamma-1}\tau^{\gamma}$ from $\sum_j\theta_j^{\gamma}\ge K^{1-\gamma}$.
\end{proof}

\noindent Only the conversion to a share uses $\widetilde\lambda$: with endpoint slack $d_c=a^{*}(p_c\mid\phi)-a_c\ge0$, its error is at most $d_c/(1-\widetilde\lambda)$ plus a term linear in $|\widetilde\lambda-\lambda|$, so ranking by $a^{*}$ is $\lambda$-free. An anchor~\cite{scott2015rate,arora2013practical} gets mass only from the contaminant, and $\mathcal{S}_\gamma$, which keeps zeros and shrinks small components, sharpens approximate anchors. Since $\widehat a^{*}_c$ divides two noisy counts, the confidence endpoint charges both samples.

\begin{corollary}[Two-sample confidence endpoint]\label{cor:finite}
Let $U_{ck}$ be one-sided Clopper--Pearson upper limits for $p_{ck}$ from $n_c$ posts at level $1-\delta_p/K$, $L_k$ the lower limits of \autoref{eq:phihat}, and $\mathcal{K}_+=\{k:L_k>0\}$, with $\bar a_\delta=\infty$ if $\mathcal{K}_+$ is empty. Then
\[
\Pr\Big[\,a_c\le \bar a_\delta(\hat p_c):=\min_{k\in\mathcal{K}_+} \frac{U_{ck}}{L_k}\,\Big]\ge 1-\delta_p-\delta_\phi,
\]
and $\bar\varepsilon_\delta(\hat p_c)=\min\{\bar a_\delta(\hat p_c)/(1-\lambda),\,1\}$ bounds $\varepsilon_c$ at the same level. A familywise version splits $\delta_p$ over $CK$ cells, not $K$.
\end{corollary}

\noindent On the joint event $\{U_{ck}\ge p_{ck},\,L_k\le\phi_k\ \forall k\}$, $a_c\le U_{ck}/L_k$ for every $k\in\mathcal{K}_+$; uncovered topics drop out. A mismatched reference voids it: the point endpoint undershoots once $p_{ck}<(1-\lambda)\varepsilon_c\widetilde\phi_k$ for some $k$ (\autoref{sec:exp:modelfree}). $\widehat s_c$ is the point used for correction and $\bar\varepsilon_\delta$ alone carries a confidence level; separating them avoids a conservative correction (\autoref{sec:exp:ablation}), and ranking by $\widehat a^{*}_c$ needs neither $\lambda$ nor $\gamma$.

\subsection{Recovering Compatible Profiles}\label{sec:method:theta}

We return a full reconstruction and a cheaper linear residual. When $\widehat a^{*}_c<1$, the latter strips the shared generator component as
\begin{equation}
\widehat g^{*}_c=\frac{\widetilde p_c-\widehat a^{*}_c\widetilde\phi}{1-\widehat a^{*}_c},
\label{eq:gstar}
\end{equation}
It needs neither $\gamma$ nor $\lambda$. \autoref{prop:resid} bounds its distance to the target by the selection slack plus the community-shaped weight, so it is close whenever both are small. If $\widehat a^{*}_c=1$, no residual mass remains and \autoref{eq:gstar} is undefined; the implementation returns this optional output as unavailable rather than dividing by zero.

\begin{proposition}[Selected-residual error]\label{prop:resid}
At population quantities let $g_c=(p_c-a_c\phi)/(1-a_c)$, $g^{*}_c=(p_c-a^{*}_c\phi)/(1-a^{*}_c)$, $d_c=a^{*}_c-a_c$, and suppose $a^{*}_c<1$. Then
\[
g^{*}_c-g_c=\frac{d_c}{1-a^{*}_c}(g_c-\phi),\qquad
\operatorname{TV}(g^{*}_c,\theta_c)
\le \frac{d_c}{1-a^{*}_c}+\frac{\varepsilon_c\lambda}{1-a_c}.
\]
The first term is selection error, vanishing under the anchor; the second is the community-shaped generator's residual bias.
\end{proposition}

\noindent Reconstruction solves \autoref{eq:witness} at $e=\widehat s_c$ via \autoref{thm:set}. If $e\lambda=0$, the witness is $y/(1-e)$; otherwise it bisects $z$ over $[K^{1-\gamma},1]$ and each coordinate equation via inner bisection. It verifies the mixture matches $\widetilde p_c$ to tolerance, returning an explicit diagnostic on failure rather than silently clipping. The clipped fixed-point iteration (our ablation) lacks this guarantee, as clipping alters the equation. Here alone $\gamma$ enters, shaping how mass is redistributed, not how much.

\begin{figure}[t]
  \vspace{-1em}
\begin{minipage}[t]{1.0\linewidth}
\removelatexerror
\begin{algorithm}[H]
\captionsetup{type=algorithm}
\caption{\toolname{} exposure estimation and profile inversion}
\label{alg:mcp_llm}
\footnotesize
\begin{algorithmic}[1]
\Require counts $X\in\mathbb{N}^{C\times K}$; reference counts $r\in\mathbb{N}^{K}$ ($n_\phi$ docs); constants $\gamma,\lambda$; cap $\varepsilon_{\max}$; levels $\delta_p,\delta_\phi$; tolerance $\eta$
\State $\widetilde p_{ck}\gets(X_{ck}+1/2)/(n_c+K/2)$; $\widetilde\phi_k\gets(r_k+1/2)/(n_\phi+K/2)$; $L_k\gets\mathrm{CP}^{-}_{\delta_\phi/K}(r_k,n_\phi)$
\ForAll{$c$}
  \State $\widehat a^{*}_c \gets \min_k \widetilde p_{ck}/\widetilde\phi_k$;\quad $\widehat\varepsilon^{\mathrm{end}}_c\gets\widehat a^{*}_c/(1-\lambda)$ \Comment{\autoref{eq:epshat}}
  \State $\widehat s_c\gets\min\!\big(\widehat\varepsilon^{\mathrm{end}}_c,\varepsilon_{\max}\big)$ \Comment{operational share}
  \If{$\widehat a^{*}_c\ge 1-\eta$}
    \State $\widehat g^{*}_c\gets\textsc{NA}$ \Comment{residual undefined at the boundary}
  \Else
    \State $\widehat g^{*}_c \gets \big(\widetilde p_c-\widehat a^{*}_c\widetilde\phi\big)/(1-\widehat a^{*}_c)$ \Comment{\autoref{eq:gstar}}
  \EndIf
  \State $y \gets \widetilde p_c-\widehat s_c(1-\lambda)\widetilde\phi$
  \If{$\widehat s_c\lambda=0$}
    \State $\widehat\theta^{(\widehat s)}_c\gets y/(1-\widehat s_c)$ \Comment{closed-form branch, \autoref{thm:set}}
  \Else
    \State $z_{\mathrm{lo}},z_{\mathrm{hi}}\gets K^{1-\gamma},1$
    \While{$z_{\mathrm{hi}}-z_{\mathrm{lo}}>\eta$} \Comment{scalar bisection, \autoref{thm:set}}
      \State $z\gets(z_{\mathrm{lo}}+z_{\mathrm{hi}})/2$; solve $(1-\widehat s_c)x_k+\tfrac{\widehat s_c\lambda}{z}x_k^{\gamma}=y_k$ per $k$
      \State \textbf{if} $\sum_k x_k<1$ \textbf{then} $z_{\mathrm{lo}}\gets z$ \textbf{else} $z_{\mathrm{hi}}\gets z$
    \EndWhile
    \State $\widehat\theta^{(\widehat s)}_c\gets x$
  \EndIf
  \State \textbf{if} $\lVert\mathcal{T}_{\widehat s_c}(\widehat\theta^{(\widehat s)}_c)-\widetilde p_c\rVert_\infty>\eta$ \textbf{then return diagnostic} \Comment{certificate}
  \State $U_c \gets \min_{k:L_k>0} \mathrm{CP}^{+}_{\delta_p/K}(X_{ck},n_c)/L_k$ \Comment{$\infty$ if no $L_k>0$; \autoref{cor:finite}}
\EndFor
\State \Return $\{\widehat\theta^{(\widehat s)}_c\},\{\widehat g^{*}_c\}$; the order of $\{\widehat a^{*}_c\}$; $\{[0,\min(U_c/(1-\lambda),1)]\}$
\end{algorithmic}
\end{algorithm}
\end{minipage}
\Description{Pseudocode of MCP-LLM. It smooths community and reference counts, computes the minimum topic-wise ratio as the exposure score and the capped share, forms the linear residual, reconstructs the profile by nested bisection on a scalar, checks that the reconstruction reproduces the counts, and computes the two-sample confidence endpoint.}
\vspace{-2em}
\end{figure}

\sstitle{Returned profile guarantees} The reconstruction certificate (\autoref{alg:mcp_llm}) confirms $\widehat\theta^{(\widehat s)}_c$ reproduces counts at the declared share, but says nothing about distance to $\theta_c$. The next result supplies this half by controlling the inverse of the map \autoref{eq:tmap}.

\begin{theorem}[Global inverse stability at a fixed share]\label{thm:stab}
Fix $s\in[0,1]$, $\lambda\in[0,1]$, $\gamma>1$ and $\phi\in\Delta^{K-1}$, and write $c_s=(1-s)+s\lambda K^{1-\gamma}$. For all $x,y\in\Delta^{K-1}$, with $d=\operatorname{TV}(x,y)$ and $\delta_s=\operatorname{TV}(\mathcal{T}_s(x),\mathcal{T}_s(y))$,
\begin{equation}
\delta_s\;\ge\;(1-s)\,d+s\lambda K^{1-\gamma}d^{\gamma}.
\label{eq:sep}
\end{equation}
Consequently, for $s<1$,
\begin{equation}
d\;\le\;\min\Big\{1,\;\frac{\delta_s}{1-s},\;\Big(\frac{\delta_s}{c_s}\Big)^{1/\gamma}\Big\}.
\label{eq:invert}
\end{equation}
At $s=1$ only the H\"older term survives, and only when $\lambda>0$; at $\lambda=0$ too, the map is constant, so no inversion is possible.
\end{theorem}

\begin{proof}[Proof Sketch]
On $A=\{k:x_k\ge y_k\}$, $d=x(A)-y(A)$; superadditivity and convexity of $t\mapsto t^{\gamma}$ give $\mathcal{S}_\gamma(x)(A)-\mathcal{S}_\gamma(y)(A)\ge K^{1-\gamma}d^{\gamma}$, and $\phi$ cancels, which yields \autoref{eq:sep}. Dropping the power term gives the Lipschitz branch, and $d\ge d^{\gamma}$ the H\"older one.
\end{proof}

\noindent Both exponents are sharp: for $x=(1,0,\dots,0)$ and $y_t=(1-t,t,0,\dots,0)$, $\delta_s=(1-s)t+s\lambda t^{\gamma}+o(t^{\gamma})$, so no Lipschitz constant below $1/(1-s)$ holds for $s<1$, and at $s=1,\lambda>0$ the H\"older exponent is at most $1/\gamma$; no coordinate floor is assumed, but the constants depend on $s,\lambda,K,\gamma$. For \circled{C2}'s selection rule, let $p=\mathcal{T}_{\varepsilon}(\theta)$, let $s<1$ be another feasible share with witness $\theta^{(s)}$, and $q=\operatorname{TV}(\psi(\theta),\theta)$. Both reproduce $p$, and $\mathcal{T}_s(\theta)-\mathcal{T}_{\varepsilon}(\theta)=(s-\varepsilon)[\psi(\theta)-\theta]$ exactly, so \autoref{thm:stab} turns $|s-\varepsilon|q$ into
\[
\operatorname{TV}(\theta^{(s)},\theta)\le\min\Big\{1,\;\frac{|s-\varepsilon|\,q}{1-s},\;\Big(\frac{|s-\varepsilon|\,q}{c_s}\Big)^{1/\gamma}\Big\}.
\]
Composing this with \autoref{thm:endpoint} closes the loop. The cap makes $s_c\le\varepsilon_{\max}<1$, so the bound always applies to the share actually inverted, and under the operating range \autoref{eq:oprange} that share satisfies $0\le s_c-\varepsilon_c\le\bar\varepsilon(p_c)-\varepsilon_c$; \autoref{eq:slack} therefore bounds its numerator. If $\theta_{ck}\le\tau$ for some topic with $\phi_k>0$, write
\begin{equation}
B_{\tau,k}=\frac{(1-\varepsilon_c)\tau+\varepsilon_c\lambda K^{\gamma-1}\tau^{\gamma}}{(1-\lambda)\phi_k},
\label{eq:btau}
\end{equation}
so that $|s_c-\varepsilon_c|\le B_{\tau,k}$ and, using only $q\le1$, the selected profile lies in an explicit ball around the generating one:
\begin{equation}
\operatorname{TV}(\theta^{(s_c)},\theta_c)\le\min\Big\{1,\;\frac{B_{\tau,k}}{1-s_c},\;\Big(\frac{B_{\tau,k}}{c_{s_c}}\Big)^{1/\gamma}\Big\}.
\label{eq:radius}
\end{equation}
With $\tau=0$ the radius vanishes, so exact anchors make the selected and generating profiles \emph{equal} under an inactive cap ($\bar\varepsilon(p_c)\le\varepsilon_{\max}$). Approximate anchoring bounds profile error but does not make the endpoint a consistent $\varepsilon_c$ estimator. The next result extends the radius to perturbed counts, references and supplied constants; topic-map error and a wrong functional form lie outside it.

\begin{proposition}[Perturbed inputs]\label{prop:perturb}
Suppose \circled{C3} inverts a perturbed observation $\widetilde p$ at share $s<1$ using a reference $\widetilde\phi$ and constants $\widetilde\lambda,\widetilde\gamma$ in place of $\phi,\lambda,\gamma$, and write $\widetilde c=(1-s)+s\widetilde\lambda K^{1-\widetilde\gamma}$. Collect the input error as
\begin{equation}
\begin{aligned}
r={}&\operatorname{TV}(p,\widetilde p)+|s-\varepsilon|\,\operatorname{TV}(\psi(\theta),\theta)
+s(1-\widetilde\lambda)\operatorname{TV}(\phi,\widetilde\phi)\\
&+s|\lambda-\widetilde\lambda|\,\operatorname{TV}(\mathcal{S}_\gamma(\theta),\phi)
+s\widetilde\lambda\,\operatorname{TV}(\mathcal{S}_\gamma(\theta),\mathcal{S}_{\widetilde\gamma}(\theta)).
\end{aligned}
\label{eq:perturb}
\end{equation}
Then $\operatorname{TV}(\widetilde\theta^{(s)},\theta)\le\min\{1,\,r/(1-s),\,(r/\widetilde c)^{1/\widetilde\gamma}\}$.
\end{proposition}

\begin{proof}[Proof Sketch]
Change inputs sequentially at $\theta$. Each is exact and linear: the share contributes $(s-\varepsilon)[\psi(\theta)-\theta]$, the reference $s(1-\widetilde\lambda)[\phi-\widetilde\phi]$, the weight $s(\lambda-\widetilde\lambda)[\mathcal{S}_\gamma(\theta)-\phi]$, and the exponent $s\widetilde\lambda[\mathcal{S}_\gamma(\theta)-\mathcal{S}_{\widetilde\gamma}(\theta)]$. Each scales a probability-vector difference; the triangle inequality collects them with $\operatorname{TV}(p,\widetilde p)$ into $r$. Both profiles share one map, so \autoref{thm:stab} converts $r$ to the radius.
\end{proof}

\noindent Reference mismatch thus enters the bound linearly through $s(1-\widetilde\lambda)\operatorname{TV}(\phi,\widetilde\phi)$ before the $1/(1-s)$ scaling, supplied constants through the share-scale terms (\autoref{sec:exp:sens}, \autoref{sec:exp:further}), and membership error through $\operatorname{TV}(p,\widetilde p)$, as misassigned posts move mass. The guarantees stay separate: \autoref{thm:endpoint} bounds share slack, \autoref{eq:radius} turns it into a deterministic profile radius, and \autoref{cor:finite} gives coverage for the share endpoint only, not a confidence ball for the profile, which would need a finite-sample composition through \autoref{thm:stab}.

\sstitle{Outputs} Each community yields four objects. The reconstructed $\widehat\theta^{(\widehat s)}_c$ is the profile for the selected share and $\widehat g^{*}_c$ its model-light companion, the order induced by $\widehat a^{*}_c$ is the prioritisation signal, and $[0,\bar\varepsilon_\delta(\hat p_c)]$ is the only output with a stated confidence level. At population quantities, the selected profile equals the generating human profile under an exact anchor with the cap inactive; otherwise \autoref{eq:radius} bounds its distance to that profile, and \autoref{prop:resid} bounds the residual output's.

\sstitle{Complexity} Shared-distribution and exposure estimation cost $O(n_\phi+CK)$. Inversion costs $O\big(CK\log^2(1/\eta)\big)$ for the nested bisections, with no data-dependent iteration count and no optimisation.
\section{Further Considerations}\label{sec:further}

\sstitle{Sourcing generator reference data} A held-out corpus suits only if, under the fixed topic map, it is output of the operative generators written without target-community context. Public human--assistant corpora and in-house generation from neutral prompts qualify when their topic distribution matches the operative generators', which the aggregates cannot test. Posts of disclosed assistant accounts do not: they imitate their communities, follow $\psi_c$ rather than $\phi$, and bias $\widetilde\phi$. The reference size sets every Clopper--Pearson limit, so it is a design choice; \autoref{sec:exp:further} traces the budget--width trade-off.

\sstitle{Reference-distribution shift and stratification} A reference from another domain or generator family shifts $\widetilde\phi$ off the operative distribution. \autoref{prop:perturb} keeps the profile cost graded, but no output reveals the mismatch: once $p_{ck}<(1-\lambda)\varepsilon_c\widetilde\phi_k$ for some topic, the point endpoint falls below the generating share and the confidence endpoint loses its guarantee. With generator metadata, \circled{C1} runs per family against a matched reference. Without it, a pooled reference fits communities whose generator mix resembles the pool's; any other mix is a mismatch of size $\operatorname{TV}(\phi_c,\widetilde\phi)$ (\autoref{sec:exp:modelfree}).

\sstitle{Supplying $\lambda$ and $\gamma$} Aggregate counts do not identify the two constants. The exposure ranking needs neither of them, and the exposure-scale interval needs neither; converting it to a share needs $\lambda$. For the profile, a platform can fit both by likelihood on a few hundred community-conditioned generations per community against the neutral reference, as \autoref{sec:exp:modelfree} does, or report the profile envelope over a declared grid (\autoref{sec:exp:sens}).

\sstitle{Internal shared-distribution construction} Where no reference corpus exists, a coordinate-wise quantile floor over the pool remains computable, and \autoref{sec:exp:main} evaluates it as a heuristic baseline. \autoref{prop:regid} shows it does not identify $\phi$ without extra cross-community structure, such as known topic silences with aligned exposure scales; making those assumptions precise is a natural extension.

\sstitle{Cached and parallel execution} After \circled{C1} estimates $\phi$, \circled{C2} and \circled{C3} are independent across communities. A platform can cache distribution limits, shard exposure estimation and inversion, and update only changed communities, refreshing references on their own schedule. \autoref{sec:exp:cost} confirms the near-linear scaling this decomposition predicts, and the options compose: stable strata share cached references while community updates run independently.
\section{Experiments}\label{sec:experiments}

Our evaluation aims to answer the following research questions.
\begin{compactitem}
\item[(\textbf{RQ1})] How does \toolname{} compare end to end with aggregate alternatives, zero-shot detectors and a label-assisted skyline?
\item[(\textbf{RQ2})] Which framework components account for its performance?
\item[(\textbf{RQ3})] Do the compatible-set geometry, the slack bound, the profile radius, and the confidence endpoint behave as predicted?
\item[(\textbf{RQ4})] Over what contamination levels does correction pay, including at none?
\item[(\textbf{RQ5})] How sensitive is the method to supplied parameters, topic resolution and the topic map?
\item[(\textbf{RQ6})] How do reference budget, community size, and moderate distribution mismatch affect deployment?
\item[(\textbf{RQ7})] Does the method hold when prompted LLMs, not the model, generate contamination, and does the model fit them?
\item[(\textbf{RQ8})] How do runtime and stage cost scale with the number of communities?
\item[(\textbf{RQ9})] What does a compatible set look like on one community, and is the selected reconstruction auditable?
\end{compactitem}

\subsection{Experimental Setup}\label{sec:exp:setup}

\sstitle{Datasets and protocol} Communities come from \textsc{20 Newsgroups} ($20$ groups, $18{,}211$ posts) and four \textsc{Reddit-clustering} subsets~\cite{muennighoff2023mteb} ($50$ subreddits, $60{,}630$ sentences). A fixed TF-IDF+NMF map, fitted on held-out text, assigns each document one of $K=24$ topics. Neither labels LLM posts, so contamination is simulated: HC3's \texttt{reddit\_eli5} ChatGPT answers~\cite{guo2023hc3} to unrelated questions form disjoint injection and reference pools ($n_\phi=2{,}000$, up to $8{,}330$); injected posts replace $\mathrm{round}(\varepsilon_c n_c)$ random member posts. With probability $\lambda$ an injected post is a pool answer on a topic drawn from $\mathcal{S}_\gamma(\theta_c)$, else a uniform one, cut to host length before topic assignment. The truth $\theta_c$ is the full member histogram. Shares are skewed (mean $0.08$, cap $0.30$); true $\lambda=0.3$, $\gamma=2.4$ are supplied.

\sstitle{Baselines} Eight baselines cover uncorrected profiling, aggregate correction, likelihood fitting, internal shared-component construction, mixture-proportion estimation, two zero-shot detectors, and a label-assisted skyline. The first five use only aggregate counts.
\begin{compactitem}
\item \emph{Observed profile}~\cite{cai2017profiling}: fit all attributed documents without source correction.
\item \emph{Corpus-$\alpha$}~\cite{liang2024monitoring}: apply one corpus-level contamination fraction to every community.
\item \emph{Pooled MLE}: fit \autoref{eq:obs} jointly from the contaminated pool with multiple initialisations.
\item \emph{Internal shared component}: replace the independent reference with a coordinate-quantile construction over the pool.
\item \emph{MPE-linear} (mixture-proportion estimation, linear residual): use the same finite-alphabet maximal mixture proportion~\cite{blanchard2010ssnd,scott2015rate} but return only the linear residual, with no inversion.
\item \emph{Fast-DetectGPT}~\cite{bao2024fastdetectgpt} and \emph{Binoculars}~\cite{hans2024binoculars}: score every post, drop those above a $5\%$ false-positive threshold set on $2{,}000$ held-out member posts per corpus, and profile the rest. Both use labelled posts the aggregate methods never see.
\item \emph{Detect-then-profile}: perturb source labels at a literature-based operating point~\cite{dugan2024raid} and refit after removal; this is a skyline rather than a reproduced detector.
\end{compactitem}

\sstitle{Metrics} Profile quality is measured against each observation's generating human profile, via Jensen--Shannon divergence (JSD, scaled by $10^{-4}$) and top-topic flip rate. Our protocol follows existing works~\cite{cai2017profiling}. Held-out likelihood is ruled out since it is constant over the compatible set. Since exposure output is an upper-endpoint score, we report $|\widehat a^{*}-a|$ and Spearman ranking rather than an unqualified contamination estimate, of the kind reported by corpus-level fraction methods~\cite{liang2024monitoring,mgtreddit2025}. Confidence endpoints are evaluated by coverage and endpoint excess, mirroring the rate-of-convergence diagnostics used for related upper-bound estimators~\cite{scott2015rate}.

\sstitle{Implementation} Experiments ran on a workstation with an Intel Core i7-14700 CPU (2.1 GHz, 20 cores) and 128 GB of DDR5 memory. Methods use Python (NumPy/SciPy); scikit-learn provides the topic model and corpus, and a root finder solves scalar inversion. We fix $\delta_p=\delta_\phi=0.025$ and verify inversions by reconstruction. We report $95\%$ CIs over $20$ independent runs, each seeding the shares and sampled generator documents; labels and the topic map stay fixed, so only injection noise varies. 
\subsection{End-to-End Comparison}\label{sec:exp:main}

This experiment answers \textbf{RQ1} by fitting every estimator on the same contaminated communities and scoring each recovered profile against the human-only profile that generated it.

\begin{table}[!h]
\centering
\vspace{-1em}
\caption{End-to-end recovery. JSD ($\times10^{-4}$) with $95\%$ CI; Flip is the top-topic change rate. Best aggregate method in bold; the bottom block scores individual posts.}
\label{tab:main}
\vspace{-1em}
\footnotesize
\setlength{\tabcolsep}{2.8pt}
\resizebox{0.7\columnwidth}{!}{%
\begin{tabular}{lrrrr}
\toprule
& \multicolumn{2}{c}{20 Newsgroups} & \multicolumn{2}{c}{Reddit} \\
\cmidrule(lr){2-3}\cmidrule(lr){4-5}
Method & JSD $\downarrow$ & Flip $\downarrow$ & JSD $\downarrow$ & Flip $\downarrow$ \\
\midrule
Observed profile & $92\!\pm\!8$ & 17.8 & $28\!\pm\!3$ & 12.6 \\
Corpus-$\alpha$ & $88\!\pm\!8$ & 16.9 & $27\!\pm\!3$ & 12.2 \\
Pooled MLE & $90\!\pm\!9$ & 17.4 & $27\!\pm\!3$ & 12.4 \\
Internal shared component & $101\!\pm\!9$ & 19.1 & $33\!\pm\!4$ & 14.5 \\
MPE-linear & $76\!\pm\!7$ & 14.6 & $24\!\pm\!3$ & 10.8 \\
\toolname{} & $\mathbf{62\!\pm\!6}$ & \textbf{11.9} & $\mathbf{20\!\pm\!2}$ & \textbf{8.7} \\
\midrule
Fast-DetectGPT & $61\!\pm\!6$ & 11.7 & $25\!\pm\!3$ & 11.0 \\
Binoculars & $58\!\pm\!6$ & 10.9 & $23\!\pm\!3$ & 10.2 \\
Detect-then-profile (skyline) & $57\!\pm\!6$ & 10.6 & $17\!\pm\!2$ & 7.6 \\
\bottomrule
\end{tabular}}
\vspace{-1em}
\end{table}

\noindent In \autoref{tab:main}, \toolname{} lowers JSD over the strongest aggregate baseline, MPE-linear, by $18.4\%$ on 20 Newsgroups and $16.7\%$ on Reddit, with paired differences of $14.0$ (CI $[9.2,18.8]$) and $4.0$ (CI $[2.2,5.8]$). These gains use the generating $\lambda$ and $\gamma$, which \autoref{sec:exp:sens} and \autoref{sec:exp:modelfree} relax. Real detectors split by post length: Binoculars beats \toolname{} on long 20 Newsgroups posts by $4.0$ (CI $[1.3,6.7]$) but trails it on short Reddit posts by $3.0$ (CI $[1.4,4.6]$), and both need labels and score every post (\autoref{sec:exp:cost}). The exposure score has $a$-scale MAE $0.024/0.027$ and ranks communities at $\rho_s=0.72\pm0.05/0.68\pm0.04$; its error includes anchor slack (\autoref{thm:endpoint}).

\begin{figure}[!h]
    \vspace{-1em}
\centering
\includegraphics[width=0.8\columnwidth]{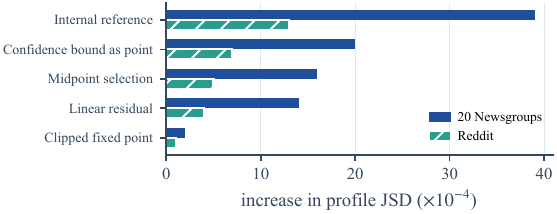}
\vspace{-1em}
\caption{Ablation cost as the increase in profile JSD ($\times10^{-4}$) over full \toolname{}.}
\Description{A signed horizontal bar chart shows that replacing the independent reference has the largest cost, followed by using a confidence bound as a point correction and midpoint selection. Clipped fixed-point iteration has maximum reconstruction residual $2.6\times10^{-4}$, versus $2.8\times10^{-13}$ for direct inversion.}
\label{fig:ablation}
\vspace{-2em}
\end{figure}

\begin{figure*}[!t]
\centering
\includegraphics[width=0.8\textwidth]{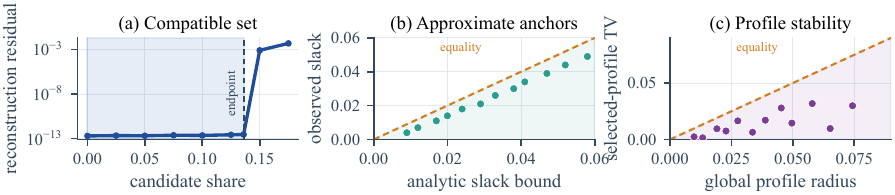}
\vspace{-1em}
\caption{Structural validation. (a)~Reconstruction residual against candidate share. (b)~Endpoint slack against its bound. (c)~Selected-profile TV against the composed radius; both scatters are one-sided, so points fall in the shaded region.}
\Description{The first panel is a log-scale residual curve with a shaded compatible interval. The second and third are scatter plots whose points all fall in the shaded region below an equality line, comparing observed slack with its theorem bound and selected-profile total variation with its global stability radius.}
\label{fig:theory}
\vspace{-1em}
\end{figure*}

\subsection{Ablation Study}\label{sec:exp:ablation}

This experiment answers \textbf{RQ2} by disabling design decisions one at a time to measure their cost in profile JSD, attributing the framework's gain to components rather than the whole pipeline.

\enlargethispage{2\baselineskip}

\autoref{fig:ablation} orders the costs. Replacing the independent reference has the largest effect, supporting \circled{C1}. The confidence endpoint and midpoint are costly point estimates because neither uses the anchor-selected upper endpoint. The MPE-linear residual retains bias $\varepsilon_c\lambda/(1-a_c)$ under an exact anchor (\autoref{prop:resid}) and is the $\widetilde\lambda\to0$ limiting case of the sensitivity sweep.

\subsection{Theoretical and Statistical Validation}\label{sec:exp:theory}

This experiment answers \textbf{RQ3} in two halves: a structural half that checks the compatible set, the slack bound, and the profile radius against what the analysis asserts, and a statistical half that checks whether the two-sample endpoint covers at its nominal level.

\autoref{fig:theory} addresses \textbf{RQ3}'s structural part. Every share in $[0,0.136]$ reconstructs the histogram, feasibility stops at the predicted endpoint, and likelihood is constant. Observed slack stays below the anchor bound; selected-profile error stays below the composed radius (\autoref{eq:radius}). The error-to-radius ratio varies five-fold: by dropping $q=\operatorname{TV}(\psi(\theta_c),\theta_c)$ in the worst simplex case, the radius is a certificate, not a forecast.

\begin{figure}[!h]
  \centering
  \vspace{-.5em}
  \includegraphics[width=\columnwidth]{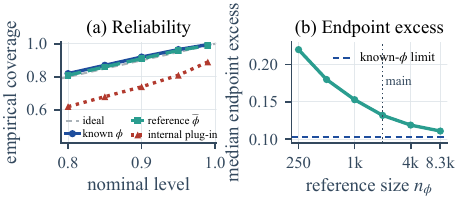}
  \vspace{-2em}
  \caption{Interval calibration on 20 Newsgroups. Only the two reference-based
  endpoints track the diagonal from above.}
  \Description{A reliability diagram shows two curves near the diagonal and a third well below it, and a semilog line plot shows endpoint excess decreasing with reference sample size.}
  \label{fig:coverage}
  \vspace{-1em}
  \end{figure}

\sstitle{Anchors, overshoot and coverage} An exact anchor (a generator topic without member posts) occurs in $6$ of $20$ newsgroups and $21$ of $50$ subreddits; for the other communities the population slack of \autoref{eq:slack} has median $0.021$ and $0.014$, while for exactly anchored ones it is zero. The endpoint exceeds the true share in $58\%$ and $52\%$ of fits ($33\%$ and $31\%$ with an exact anchor), and of the $140$ fits with the largest excess, $99$ fall in the two lowest strata (\autoref{sec:exp:regime}). At $95\%$ nominal, the confidence endpoint covers $96.0\%$ and $95.8\%$ (\autoref{fig:coverage}); its excess falls from $0.22$ to $0.11$ as $n_\phi$ grows from $250$ to $8{,}330$, and an internal reference drops it to $81\%$ and $79\%$ (\autoref{prop:regid}).

\subsection{Contamination Regime}\label{sec:exp:regime}

This experiment answers \textbf{RQ4} by stratifying the main runs by each community's realised share and adding a zero-injection control, so that the pooled comparison of \autoref{sec:exp:main} can be read as a function of how much was generated rather than as a single average.

\begin{figure}[!h]
\centering
\includegraphics[width=0.8\columnwidth]{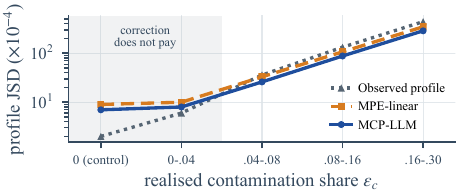}
\vspace{-1em}
\caption{Profile JSD by realised contamination share on 20 Newsgroups. Shading marks where correcting does not pay.}
\Description{A log-scale line plot with three series over five contamination strata. All three rise steeply with the share; the two corrected series sit above the uncorrected one in the leftmost strata and below it in the rest.}
\label{fig:regime}
\vspace{-1em}
\end{figure}

\begin{figure}[!hb]
\centering
\vspace{-1em}
\includegraphics[width=\columnwidth]{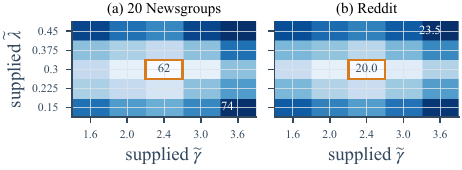}
\vspace{-2em}
\caption{Profile JSD under joint perturbation of $\lambda$ and $\gamma$; labelled cells are the default (boxed) and the worst per panel.}
\Description{Two heatmaps for 20 Newsgroups and Reddit show the lowest profile error in the ringed cell at lambda 0.3 and gamma 2.4, with gradual increases away from it.}
\label{fig:sensitivity}
\vspace{-1em}
\end{figure}

\begin{figure*}[!t]
\centering
\includegraphics[width=0.75\textwidth]{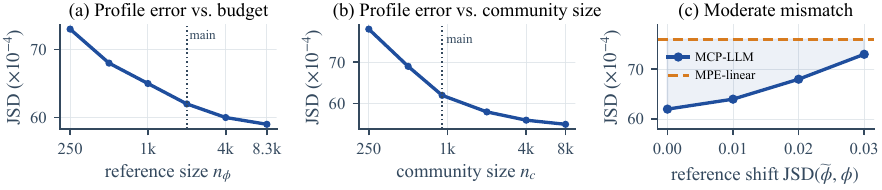}
\vspace{-1em}
\caption{Deployment behaviour on 20 Newsgroups (Reddit in text); panel (c) also marks the MPE-linear baseline.}
\Description{Three panels. The first two are decreasing curves against reference size and community size on log axes. The third has an increasing mismatch curve beneath a horizontal aggregate-baseline line.}
\label{fig:deployment}
\vspace{-1em}
\end{figure*}

\autoref{fig:regime} splits the headline result. Error grows almost quadratically in the share for every method, so the pooled cells of \autoref{tab:main} reflect the injection distribution's heavy tail: the top stratum holds $10\%$ of communities but almost half the pooled error, and the strata reweight to those cells. \toolname{} stays below MPE-linear at every level, and its margin over uncorrected counts widens with the share. The two lowest strata reverse the ordering (shaded): below a roughly $4\%$ share both corrections add more error than they remove, because even at zero injection an approximate anchor yields a positive endpoint, a selection slack that \autoref{eq:gstar} inherits. Reddit crosses over in the same stratum.
\subsection{Sensitivity and Robustness}\label{sec:exp:sens}

This experiment answers \textbf{RQ5} by re-running the pipeline over a joint grid of the supplied $\lambda$ and $\gamma$, and then under other topic maps.

In \autoref{fig:sensitivity}, exposure ranking is invariant to both constants and profile JSD changes smoothly, as \autoref{prop:perturb} predicts; error grows faster with $\widetilde\lambda$ because conversion divides by $1-\widetilde\lambda$. At the worst cells \toolname{} stays only narrowly below MPE-linear ($74$ against $76$ on 20 Newsgroups, $23.5$ against $24$ on Reddit), so most of the margin in \autoref{tab:main} relies on constants near the generating ones. Over $K=12,18,24,36,48$, JSD is $72,66,62,61,63$: finer maps sharpen anchors but thin counts; the predeclared $K=24$ was not tuned.

\sstitle{Topic representation} Since the guarantees assume a fixed map, we also refit it at $K=24$ on 20 Newsgroups and repeat injection. Over five NMF seeds, \toolname{} spans $60$--$65$ (mean $62.6$) and MPE-linear $74$--$79$ (mean $76.4$); after Hungarian alignment the limiting topic agrees across all seeds in $17$ of $20$ communities, and the endpoint moves by a median $0.007$. LDA~\cite{blei2003lda} gives $69$ against $82$, and BERTopic~\cite{grootendorst2022bertopic}, reduced to $24$ topics with outliers reassigned, $57$ against $71$; the margin follows anchor sharpness (median slack $0.031$, $0.021$ and $0.016$ for LDA, NMF and BERTopic).

\subsection{Deployment Analysis}\label{sec:exp:further}

This experiment answers \textbf{RQ6} by varying three quantities a deployment controls or inherits---reference size, community size, and the reference's match to the operative generator---and measuring what each costs the reconstructed profile.

\autoref{fig:deployment} answers \textbf{RQ6}. A reference budget of $n_\phi=2{,}000$ captures most of the gain; increasing it to $8{,}330$ lowers JSD by only three points on 20 Newsgroups and under one on Reddit. Community size matters as much: quartering it costs more than quadrupling the reference saves. This two-sample uncertainty follows \autoref{cor:finite} and propagates to profile scale by \autoref{prop:perturb}. Moderate reference mismatch degrades gradually, and the displayed range remains better than MPE-linear; \autoref{sec:exp:modelfree} pushes mismatch to a different generator family and reports what it costs the confidence endpoint.
\subsection{Prompted Contamination}\label{sec:exp:modelfree}

This experiment answers \textbf{RQ7} by replacing the model-conforming injection with posts that LLMs write from community context, so neither contamination nor reference follows \autoref{eq:obs} by construction, and tests how well that equation fits them.

\begin{table}[!h]
\centering
\vspace{-1em}
\caption{Prompted contamination, profile JSD ($\times10^{-4}$); mix: three generators per community; bold: row best per dataset.}
\label{tab:robust}
\vspace{-1em}
\footnotesize
\setlength{\tabcolsep}{2.2pt}
\resizebox{\columnwidth}{!}{%
\begin{tabular}{lrrrrrrrr}
\toprule
& \multicolumn{4}{c}{20 Newsgroups} & \multicolumn{4}{c}{Reddit} \\
\cmidrule(lr){2-5}\cmidrule(lr){6-9}
Contamination, reference & Obs. & MPE & Ours & Bino. & Obs. & MPE & Ours & Bino. \\
\midrule
Model-conforming, matched & 92 & 76 & 62 & \textbf{58} & 28 & 24 & \textbf{20} & 23 \\
Prompted, matched & 61 & 50 & \textbf{43} & 49 & 21 & 18 & \textbf{16} & 20 \\
Prompted mix, pooled & 62 & 53 & \textbf{48} & 50 & 21 & 19 & \textbf{17} & 20 \\
Prompted mix, ChatGPT & 62 & 58 & 56 & \textbf{50} & 21 & \textbf{20} & \textbf{20} & \textbf{20} \\
\bottomrule
\end{tabular}}
\vspace{-1em}
\end{table}

\sstitle{Protocol} GPT-4o-mini, Llama-3.1-8B-Instruct~\cite{dubey2024llama3} and Qwen2.5-7B-Instruct~\cite{yang2024qwen25} each write posts from a community's name and five member posts, at that community's lengths, and answer $2{,}000$ context-free HC3 questions as their reference. Injection follows \autoref{sec:exp:setup}. \autoref{tab:robust} compares one generator per community with its own reference, a Dirichlet$(1,1,1)$ mix of the three with an equally pooled reference, and that mix with the ChatGPT reference. \toolname{} uses constants fitted on separate posts, averaged for mixes.

\sstitle{Profile recovery} With a matched reference \toolname{} leads MPE-linear by $14.0\%$ on 20 Newsgroups and $11.1\%$ on Reddit (paired $7.0$, CI $[3.9,10.1]$; $2.0$, CI $[0.9,3.1]$), and with a pooled reference by $9.4\%$ and $10.5\%$ ($5.0$, CI $[2.2,7.8]$; $2.0$, CI $[0.7,3.3]$). With the mismatched ChatGPT reference the lead vanishes ($2.0$, CI $[-0.6,4.6]$; $0.0$, CI $[-1.1,1.1]$). At $95\%$ nominal, the confidence endpoint covers $95.0\%$/$95.1\%$ of fits with a matched reference, $91.5\%$/$92.8\%$ with a pooled one, and only $70.5\%$/$74.4\%$ under mismatch. Binoculars trails \toolname{} unless the reference is mismatched.

\sstitle{Model fit} On $300$ extra prompted posts per community and generator, we fit $(\lambda,\gamma)$ by likelihood on half of the communities and score held-out JSD on the rest. The shared component alone leaves $371$, linear imitation ($\gamma=1$) $148$, and power sharpening $97$, against a split-half noise floor of $74$. A one-sided likelihood-ratio test rejects $\gamma=1$ for every generator ($p<10^{-6}$), with $\widehat\gamma=2.6$, $2.2$ and $2.3$ and $\widehat\lambda=0.34$, $0.27$ and $0.29$ for GPT-4o-mini, Llama and Qwen, bracketing the main study's $0.3$ and $2.4$. \autoref{eq:obs} thus fits well but not exactly. If generators imitated linearly but $\widetilde\gamma=2.4$ were supplied, \toolname{} would trail MPE-linear on 20 Newsgroups ($79$ against $74$).
\subsection{Efficiency and Scalability}\label{sec:exp:cost}

This experiment answers \textbf{RQ8} by sweeping community count on one core and decomposing the pipeline into its three stages, separating certification cost from estimation cost.

\begin{figure}[!h]
\centering
\vspace{-1em}
\includegraphics[width=\columnwidth]{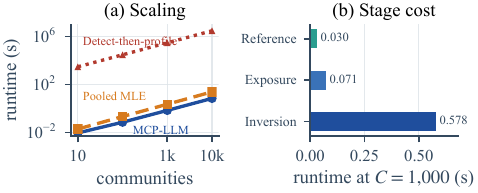}
\vspace{-2em}
\caption{One-core cost: (a)~aggregate runtimes and detector estimate ($3.13$ posts/s); (b)~\toolname{} stages at $C=1{,}000$.}
\Description{The first panel is a log-log runtime comparison between measured MCP-LLM and pooled-MLE costs and an estimated per-post detector workload. The second decomposes MCP-LLM runtime into reference, exposure, and inversion stages.}
\label{fig:efficiency}
\vspace{-1em}
\end{figure}

In \autoref{fig:efficiency}, runtime grows from $0.009$ seconds at $10$ communities to $6.77$ seconds at $10{,}000$, as the $O(CK\log^2(1/\eta))$ analysis predicts, while pooled MLE is slower throughout and reaches $23.7$ seconds. At $C=1{,}000$, reference, ratios and inversion take $0.030$, $0.071$ and $0.578$ seconds; caching the reference leaves $0.649$ seconds, which $20$ cores shard to about $0.032$ seconds each. Item-level detection~\cite{cheng2025finegrained} costs an estimated $320$\,ms per post ($3.13$ posts/s); at $910$ posts per community it is about $4.3\times10^{5}$ times slower at $C=1{,}000$. 
\subsection{Qualitative Study}\label{sec:exp:case}

This study answers \textbf{RQ9} by walking one community through the framework end to end, letting the compatible set, selected share, and resulting reconstruction be read off one case.

\begin{figure}[!h]
    \vspace{-2em}
\centering
\begin{minipage}{0.465\linewidth}
\centering
\includegraphics[width=\linewidth]{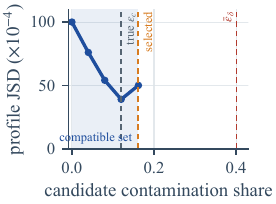}
\vspace{-2em}
\caption{Profile error across candidate shares for one community; shading is the compatible set.}
\Description{A curve of profile JSD against candidate contamination share falls from 100 at zero to 39 at the true share and rises to 50 at the right endpoint of a shaded interval, with dashed vertical markers for the true share, the selected share, and the confidence endpoint at 0.401.}
\label{fig:case}
\end{minipage}%
\hfill
\begin{minipage}{0.5\linewidth}
\centering
\removelatexerror
\captionsetup{type=table}
\captionof{table}{Topic mass ($\times10^{2}$) for one community at $\varepsilon_c=0.12$: its four largest member topics and the two topics the generator inflates most. Bold: closest to truth.}
\label{tab:case}
\vspace{-1em}
\footnotesize
\setlength{\tabcolsep}{3.4pt}
\resizebox{\linewidth}{!}{%
\begin{tabular}{lrrrr}
\toprule
Topic & Truth & Observed & MPE-linear & \toolname{} \\
\midrule
orbit, launch & 27.3 & $\mathbf{27.4}$ & 30.5 & 28.8 \\
mission, nasa & 19.6 & $\mathbf{20.1}$ & 22.4 & 21.9 \\
satellite, data & 11.4 & 9.9 & 10.3 & $\mathbf{10.6}$ \\
telescope, sky & 9.5 & 7.1 & 7.8 & $\mathbf{8.1}$ \\
important, consider & 0.3 & 1.6 & $\mathbf{0.1}$ & $\mathbf{0.1}$ \\
steps, follow & 0.2 & 1.2 & $\mathbf{0.0}$ & $\mathbf{0.0}$ \\
\bottomrule
\end{tabular}}
\end{minipage}
\vspace{-2em}
\end{figure}

Community \texttt{sci.space} has $1{,}043$ posts at a $0.12$ true share; we show a run whose endpoint overshoots. Every share in $[0,0.162]$ reconstructs its smoothed histogram (likelihood gap $<10^{-11}$), so fit cannot choose. Profile JSD (\autoref{fig:case}) falls from $100$ at zero share to $39$ at truth and rises to $50$ at the endpoint, overshooting because its limiting topic, \emph{steps, follow}, keeps a few member posts; only the confidence endpoint ($0.401$) carries a stated level. Both corrections satisfy $(1-\widehat a^{*})\widehat g^{*}_k=(1-\widehat s)\widehat\theta_k+\widehat s\lambda\mathcal{S}_\gamma(\widehat\theta)_k$ on all $24$ topics (\autoref{tab:case}). Both remove the sixfold generator inflation but over-restore the two dominant topics; \toolname{} also removes the sharpened mass (\autoref{prop:resid}) and is closer on all four member topics (JSD $50$ vs.\ $59$).
\FloatBarrier
\section{Conclusion}\label{sec:conclusion}

Profiling breaks when content is generated, since counts cannot isolate the generated share. \toolname{} estimates the generator distribution from an independent reference, computes each community's maximal exposure, and reconstructs the human profile. Within the stated model, the reference is necessary, likelihood is flat over the compatible set, and stability bounds profile error under an approximate anchor; the endpoint is exact only under an exact anchor. Empirically, its gain over linear correction holds with supplied constants and shrinks under prompted contamination. Future work could estimate the shared weight and detect reference mismatch.

\begin{acks}
This work was supported by Australian Research Council (DP240101108, DP240101547, DP260100326, LP230200892, LP240200546, DE260100673).
\end{acks}

\section*{Ethical Considerations}\label{sec:ethics}

The study uses controlled injection of existing and newly prompted LLM text into public corpora; it makes no measurement claim about deployed contamination and involves no human subjects. A deployed output would be a prioritisation signal, and two properties govern responsible use. First, only the interval carries a stated confidence level. The selected endpoint is a structural choice---the largest compatible share---rather than a calibrated contamination estimate, unless an exact anchor condition holds; reporting it as a calibrated percentage misreads the method. Second, a community's mass on topics prominent in the generator distribution can inflate its selected endpoint even at zero contamination. This could over-rank legitimate communities whose topic mix resembles that distribution, including templated technical discussion or communities using assistive writing tools. Deployments should therefore treat the ordering as a triage signal checked against the interval, not as evidence about any community. \toolname{} never labels an account, removing one class of harm.

\section*{Declaration of generative AI use}
\label{sec:disclosure}
The author(s) used ChatGPT for English proofreading, reviewed all edits, and take full responsibility for the content.

\bibliographystyle{ACM-Reference-Format}
\balance
\bibliography{ref}

\end{document}